\documentclass[aps,prd,amsmath,amssymb,superscriptaddress,preprintnumbers,twocolumn,10pt,nofootinbib]{revtex4-1}
\usepackage{graphicx}
\usepackage{dcolumn}
\usepackage{bm}
\usepackage{amssymb}
\usepackage{latexsym}
\usepackage{booktabs}
\usepackage{amsmath}
\usepackage{multirow}
\usepackage{url}
\usepackage{footnote}
\usepackage{threeparttable}
\usepackage[colorlinks=true, linkcolor=blue, citecolor=blue]{hyperref}
\usepackage[bottom]{footmisc}

\usepackage[normalem]{ulem}
\usepackage{color}
\usepackage{array}
\usepackage{enumerate}
\usepackage{adjustbox}
\usepackage{makecell}
\usepackage{diagbox}
\usepackage{epstopdf}
\usepackage{epsfig}
\usepackage{longtable}
\usepackage{supertabular}
\usepackage{algorithm}
\usepackage{pifont}
\usepackage{algorithmic}
\usepackage{changepage}
\usepackage{setspace}
\begin{document}
\title{Reversal in Dark-Sector Energy Transfer: An Imprint on Cosmic Structure Formation}

\author{Sheng-Han Zhou}\email{zhoushenghan@stumail.neu.edu.cn}
\affiliation{Liaoning Key Laboratory of Cosmology and Astrophysics, College of Sciences, Northeastern University, Shenyang 110819, China}

\author{Tian-Nuo Li}\thanks{Corresponding author}\email{litiannuo@ucas.ac.cn}
\affiliation{School of Fundamental Physics and Mathematical Sciences, Hangzhou Institute for Advanced Study, UCAS, Hangzhou 310024, China}
\affiliation{Liaoning Key Laboratory of Cosmology and Astrophysics, College of Sciences, Northeastern University, Shenyang 110819, China}

\author{Guo-Hong Du}\email{duguohong@stumail.neu.edu.cn}
\affiliation{Liaoning Key Laboratory of Cosmology and Astrophysics, College of Sciences, Northeastern University, Shenyang 110819, China}

\author{Yun-He Li}\email{liyunhe@mail.neu.edu.cn}
\affiliation{Liaoning Key Laboratory of Cosmology and Astrophysics, College of Sciences, Northeastern University, Shenyang 110819, China}

\author{Xin Zhang}\thanks{Corresponding author}\email{zhangxin@neu.edu.cn}
\affiliation{Liaoning Key Laboratory of Cosmology and Astrophysics, College of Sciences, Northeastern University, Shenyang 110819, China}
\affiliation{MOE Key Laboratory of Data Analytics and Optimization for Smart Industry, Northeastern University, Shenyang 110819, China}
\affiliation{National Frontiers Science Center for Industrial Intelligence and Systems Optimization, Northeastern University, Shenyang 110819, China}

\begin{abstract}

Recent cosmological analyses of interacting dark energy (IDE) suggest a possible reversal in energy transfer between cold dark matter and dark energy. In this work, we investigate whether such a reversal leaves an imprint on cosmic structure. We find that unidirectional IDE models, in which the direction of energy transfer remains unchanged, cannot fully reproduce the linear matter power spectrum of a sign-changing IDE (SIDE) model across scales and epochs. Specifically, the wavenumber-averaged power-spectrum excess of the SIDE model over the unidirectional IDE models peaks shortly before the reversal and reaches about $4.6\%$ at the reversal, $a_\beta\simeq0.543$. We highlight that the linear matter power spectrum indeed retains an imprint of the reversal in dark-sector energy transfer, motivating future tests of such reversals using observational data.

\end{abstract}

\maketitle

\section{Introduction}
In the $\Lambda$ cold dark matter ($\Lambda$CDM) model, the accelerated expansion of the late-time Universe is driven by the cosmological constant $\Lambda$, which has a constant energy density. However, recent combined analyses of baryon acoustic oscillation (BAO) measurements from the Dark Energy Spectroscopic Instrument (DESI) DR2, cosmic microwave background (CMB) observations, and type~Ia supernova (SN) datasets have shown a $2.8$–$4.2\sigma$ preference for the $w_0w_a$CDM model over the $\Lambda$CDM model~\cite{DESI:2025zgx,DES:2025sig}. These findings have prompted further studies into the nature of dark energy (DE) and possible extensions to the $\Lambda$CDM model~\cite{Giare:2024gpk,Jiang:2024xnu,Du:2024pai,Yang:2024kdo,Gialamas:2024lyw,Ye:2024ywg,Liu:2024yib,Li:2024qus,Du:2025iow,Park:2024pew,Shajib:2025tpd,Chaussidon:2025npr,Pang:2025lvh,Paliathanasis:2025cuc,Scherer:2025esj,Giare:2024oil,Liu:2025mub,Teixeira:2025czm,Cheng:2025lod,Silva:2025twg,Ishak:2025cay,Li:2025ops,Smith:2025icl,Li:2025dwz,Lemos:2025bgy,Ling:2025lmw,Liu:2025myr,Li:2025htp,Wu:2024faw,Wang:2025djw,RoyChoudhury:2025iis,Zhang:2025dwu,Zhou:2025nkb,Ozulker:2025ehg,Wang:2024dka,Li:2025vuh,Specogna:2025guo,Herold:2025hkb,Ormondroyd:2025iaf,Fazzari:2025lzd,Song:2025bio,Lee:2025pzo,Santos:2025wiv,Kessler:2025kju,Yin:2026gss,Li:2026hwq,Turner:2026vzp,Ribeiro:2026lyd,Yang:2025gaz,Yang:2026yaq,Du:2025xes,Pedrotti:2026ncd,Yao:2025twv,Fortunato:2025qxc,Zhou:2026dti,Xu:2026sbw,Zhang:2026axl,Ling:2026awm,Du:2026ktt,Li:2026jgg,Du:2026qtq,Silva:2026ine,Feng:2026pzs,Zhang:2026yxa,Giare:2026opg,Giare:2026gdn,Du:2026cly,Wang:2026crv,Li:2026ldf,Zheng:2026tye,Wang:2026esu,Liu:2026xfl,Anchordoqui:2026vzm,Clini:2026kdj}; for recent reviews, see, e.g., Refs.~\cite{CosmoVerseNetwork:2025alb,Cai:2025mas,Anchordoqui:2026hys,Ren:2026jyw,Li:2026asg,Giare:2026oti,Zhang:2026zbs}.

Nevertheless, BAO and SN observations primarily probe cosmological distances, but different dark energy models can produce similar expansion histories~\cite{Kunz:2007rk}. Therefore, the observational preference for $w_0w_a$CDM does not provide conclusive evidence that the DE equation of state (EoS) itself evolves. For example, in interacting dark energy (IDE) models~\cite{Wetterich:1994bg,Anderson:1997un,Zimdahl:2001ar,Zhang:2005rj,Zhang:2005rg,Wang:2016lxa,Li:2024qso,Li:2025muv,vanderWesthuizen:2025rip,Sabogal:2026bsw,Guedezounme:2026wfy}, non-gravitational energy exchange between DE and cold dark matter (CDM) can alter the evolution of the DE density~\cite{Opher:2004px,Wang:2004cp} and thereby yield an expansion history similar to that of an uncoupled model with dynamical DE~\cite{Stefancic:2003bj,Huey:2004qv,Khoury:2025txd,Wang:2025znm,Li:2026xaz}. Depending on the form of the interaction, the resulting density evolution can mimic a crossing of the phantom divide even when the intrinsic EoS parameter of DE is fixed at $w=-1$~\cite{Sola:2005et,Feng:2004Quintom,Zhang:2005kj,Zhang:2005hs,Zhang:2006qu,Das:2005yj,Zhang:2009un}.

Phenomenological IDE models have long provided a simple way to describe energy transfer between DE and CDM~\cite{Dalal:2001dt,Guo:2007zk}. The coupling function $\beta(a)$ governs the energy transfer, and when it evolves with time and crosses zero, the direction of energy transfer reverses. Such models are referred to as sign-changing interacting dark energy (SIDE) models~\cite{Cai:2009ht,Li:2011ga,Guo:2017deu}. Recently,~\citet{Li:2025owk} constrained SIDE models using DESI, CMB, and SN data, finding evidence for a reversal in the energy-transfer direction at up to $4.1\sigma$, with energy flowing from CDM to DE at early times and from DE to CDM at late times. Other studies of SIDE models can be found in Refs.~\cite{Guedezounme:2025wav,Figueruelo:2026eis,Li:2026mbh}. Nonparametric methods also allow the coupling function to be reconstructed without assuming a specific functional form~\cite{Abedin:2025yru}, and some reconstructed mean coupling histories exhibit a similar reversal~\cite{Bonilla:2021dql,Li:2025ula}.

Although different IDE models can have the same background expansion history~\cite{LopezHonorez:2010Coupled,Clemson:2011an,Petri:2025swg}, energy transfer also affects the growth of CDM density perturbations~\cite{Li:2023fdk}, making structure growth a further probe of the interaction history. The amplitude of CDM density perturbations measures the magnitude of the density fluctuations and reflects their accumulated growth. Models with different time dependences of $\beta$ can therefore yield comparable amplitudes at a given epoch despite differences in their perturbation growth rates. Is a reversal in energy transfer therefore necessary to reproduce the growth of structure predicted by a SIDE model, or can a unidirectional IDE model with time-varying strength but an unchanged energy-transfer direction produce similar growth?

In this work, we investigate whether unidirectional IDE models can reproduce the linear total-matter power spectrum of a SIDE model. We find that, at the scale factor of the energy-transfer reversal, $a_\beta\simeq0.543$ ($z_\beta\simeq0.842$), the matter power spectrum of the SIDE model is enhanced by about $4.6\%$ on average relative to that of a unidirectional IDE model. We highlight that the linear matter power spectrum indeed retains an imprint of the reversal in dark-sector energy transfer, motivating future tests of such reversals using observational data.

\section{Methodology}\label{sec2}

\subsection{Dark-sector interaction}

In a flat Friedmann--Robertson--Walker universe in which DE with $w=-1$ exchanges energy with CDM, the background densities obey
\begin{gather}
\dot{\rho}_{\rm de}+3H(1+w)\rho_{\rm de} = Q, \\
\dot{\rho}_{\rm c}+3H\rho_{\rm c} = -Q.
\end{gather}
Here, we consider $Q=\beta(a)H\rho_{\rm de}$, where $a=(1+z)^{-1}$ is the scale factor, $H$ is the Hubble parameter, and $\beta(a)$ is the dimensionless coupling function. Positive $Q$ denotes energy transfer from CDM to DE. 

The energy--momentum transfer four-vector is parallel to the CDM four-velocity, so there is no momentum transfer in the CDM rest frame. Following Ref.~\cite{Li:2023fdk}, we set $\delta Q=Q\delta_{\rm de}$ for this interaction. In the CDM-comoving synchronous gauge, the CDM continuity equation reads
\begin{equation}
\dot{\delta}_{\rm c}
= S+\frac{Q}{\rho_{\rm c}}(\delta_{\rm c}-\delta_{\rm de}),
\label{eq:cdm_continuity}
\end{equation}
where $\delta_{\rm c}=\delta\rho_{\rm c}/\rho_{\rm c}$ and $\delta_{\rm de}=\delta\rho_{\rm de}/\rho_{\rm de}$ are the CDM and DE density contrasts, respectively. The metric compression rate is $S=-\dot h_{\rm syn}/2$, with $h_{\rm syn}$ denoting the trace of the scalar spatial metric perturbation.

We use a modified version of \texttt{IDECAMB}~\cite{Lewis:1999bs,Li:2023fdk} to compute the background expansion history and linear total-matter power spectrum of the IDE models and evolve the perturbations using the extended parametrized post-Friedmann framework~\cite{Fang:2008sn,Li:2014eha}.

\subsection{Reference and unidirectional reconstructions}

We consider a SIDE model with the linear coupling $\beta_{\rm SIDE}(a)=\beta_0 a+\beta_e(1-a)$~\cite{Li:2011ga,Guo:2017deu,Li:2025owk}, where $\beta_0$ and $\beta_e$ denote the present-day and early-time values of the coupling, respectively. We perform a comprehensive cosmological analysis of the SIDE model using DESI DR2 BAO~\cite{DESI:2025zgx}, DES-Dovekie SN~\cite{DES:2025sig}, and CMB data\footnote{The CMB likelihood combines Planck PR4 \texttt{CamSpec} high-$\ell$ TT, TE, and EE spectra~\cite{Efstathiou:2019mdh,Planck:2018vyg,Rosenberg:2022sdy}, Planck \texttt{Commander} low-$\ell$ temperature and \texttt{SimAll} low-$\ell$ polarization~\cite{Planck:2018vyg,Planck:2019nip}, and joint Planck NPIPE PR4 and ACT DR6 lensing~\cite{ACT:2023dou}.}. We sample the posterior with \texttt{Cobaya}~\cite{Torrado:2020dgo} and obtain the best fit with \texttt{BOBYQA}~\cite{Powell:2009}, yielding $\chi^2_{\min}=12622.1$. The best-fit coupling parameters are $\beta_e=1.71$ and $\beta_0=-1.44$, with a zero crossing at $a_\beta\simeq0.543$. The corresponding cosmological parameters are $H_0=66.96~{\rm km\,s^{-1}\,Mpc^{-1}}$, $\Omega_{\rm b}h^2=0.0222$, $\Omega_{\rm c}h^2=0.1815$, $n_s=0.9652$, $\ln(10^{10}A_s)=3.0463$, and $\tau=0.0550$. We use the unrounded values in all calculations.

In this work, we expand the coupling history in a degree-23 Bernstein basis,
\begin{equation}
\beta(a)=\sum_{j=0}^{23} c_j \binom{23}{j} x^j(1-x)^{23-j},
\end{equation}
where $x$ is the scale factor rescaled linearly to run from 0 at the start of the reconstruction ($a\simeq0$) to 1 today ($a=1$).

For the unrestricted reconstruction, $c_j\in[-4,4]$. We initialize the cosmological parameters at the SIDE best fit and the coefficients at $\beta_{\rm SIDE}(a)$ evaluated at 24 equally spaced scale factors across this interval. We minimize the quadratic mean of the root-mean-square (rms) values of the two log ratios $\ln[H(a)/H_{\rm SIDE}(a)]$ and $\ln[P_m(k,a)/P_{\rm SIDE}(k,a)]$. We adopt the best-fitting unrestricted reconstruction as our reference and denote it by FREE. It matches the SIDE expansion history and linear total-matter power spectrum to numerical precision on the matching grid. Its coupling history and cosmological parameters remain fixed in subsequent comparisons.

Because the basis functions are nonnegative and sum to unity, coefficient bounds enforce the same bounds on $\beta(a)$ throughout the interval. The nonpositive (NEG) and nonnegative (POS) branches have bounds
\begin{align}
\mathrm{NEG}:&\quad c_j\in[-4,0],\\
\mathrm{POS}:&\quad c_j\in[0,4].
\end{align}
Energy can flow only from DE to CDM in NEG and only from CDM to DE in POS.

\subsection{Matter power spectrum matching}

Both unidirectional branches match the expansion history of FREE with a subpercent rms logarithmic mismatch, as shown in Appendix~\ref{background}. In IDE, energy exchange changes the CDM abundance and enters its density-perturbation equation, so similar expansion histories can yield different growth histories. We therefore fit the linear total-matter power spectrum $P_m(k,a)$ in each branch by varying the Bernstein coefficients $c_j$ and the six cosmological parameters listed in Table~\ref{tab:parameter_bounds}.

\begin{table}[htbp]
\centering
\caption{Flat priors on the cosmological parameters varied in the power-spectrum fits.}
\label{tab:parameter_bounds}
\renewcommand{\arraystretch}{1.2}
\begin{tabular*}{0.7\columnwidth}{@{\hspace{0.06\columnwidth}\extracolsep{\fill}}cc@{\hspace{0.06\columnwidth}}}
\hline\hline
\textbf{Parameter} & \textbf{Prior} \\
\hline
$\Omega_{\rm b}h^2$ & $\mathcal{U}[0.020,0.025]$ \\
$\Omega_{\rm c}h^2$ & $\mathcal{U}[0.05,0.25]$ \\
$H_0\ [{\rm km\,s^{-1}\,Mpc^{-1}}]$ & $\mathcal{U}[60,80]$ \\
$\tau$ & $\mathcal{U}[0.02,0.12]$ \\
$\ln(10^{10}A_s)$ & $\mathcal{U}[2.90,3.20]$ \\
$n_s$ & $\mathcal{U}[0.90,1.10]$ \\
\hline\hline
\end{tabular*}
\end{table}

Let $P_X$ denote the linear total-matter power spectrum of a model in branch $X\in\{\mathrm{NEG},\mathrm{POS}\}$ and $P_{\mathrm{FREE}}$ the spectrum of FREE. We quantify the mismatch by
\begin{equation}
d_{P,q}=\left[\frac{1}{N_q}\sum_{i,j}
\left|\ln\frac{P_X(k_j,a_i)}{P_{\mathrm{FREE}}(k_j,a_i)}\right|^q\right]^{1/q},
\label{eq:dp}
\end{equation}
where $i$ indexes the centers $a_i$ of $N_a=69$ equal-width scale-factor bins, $j$ indexes $N_k=120$ logarithmically spaced wavenumbers $k_j$ over $k\in[0.005,0.2]~h\,{\rm Mpc}^{-1}$, and $N_q$ counts the sampled pairs. As a power mean, $d_{P,q}$ is nondecreasing in $q$ for fixed spectra on a common grid. Both distances are evaluated without observational likelihood weighting.

For $q=2$, $d_{P,2}$ is the standard rms logarithmic mismatch over $N_2=N_aN_k=8280$ pairs. It measures the overall agreement across scales and epochs.

In the limit $q\to\infty$, $d_{P,\infty}$ is the largest absolute logarithmic mismatch over $N_\infty=(N_a+1)N_k=8400$ pairs, including $a=1$ at each wavenumber. Minimizing it tests whether the residual near the reversal survives when the fit targets the largest mismatch.

For each branch we minimize the two distances separately with \texttt{BOBYQA} from multiple starting points. The best fit for $d_{P,2}$ provides an additional starting point for minimizing $d_{P,\infty}$. We evaluate both distances for all candidates and retain the best fit for each criterion within each branch.

\section{Results and Discussion}\label{sec3}

\begin{figure}[htbp]
\centering
\includegraphics[width=0.95\columnwidth]{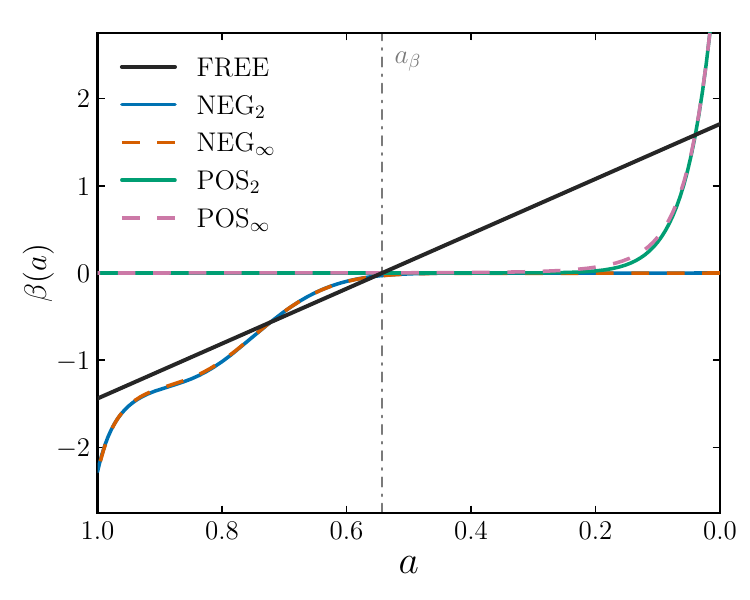}
\caption{Coupling histories for FREE and the unidirectional fits. The vertical line marks the reversal in energy transfer at $a_\beta$.}
\label{fig1}
\end{figure}

\begin{table*}[t]
\centering
\caption{Power-spectrum distances and cosmological parameters. Subscripts $2$ and $\infty$ denote fits minimizing the rms and maximum absolute logarithmic mismatches, respectively. The other distance is evaluated from the same fitted spectrum.}
\label{tab:results}
\renewcommand{\arraystretch}{1.2}
\begin{tabular*}{\textwidth}{@{\hspace{0.03\textwidth}\extracolsep{\fill}}cccccc@{\hspace{0.03\textwidth}}}
\hline\hline
\textbf{Distance / Parameter} & $\bm{\mathrm{FREE}}$ & $\bm{\mathrm{NEG}_2}$ & $\bm{\mathrm{NEG}_\infty}$ & $\bm{\mathrm{POS}_2}$ & $\bm{\mathrm{POS}_\infty}$ \\
\hline
$d_{P,2}$ & $0$ & $0.0270$ & $0.0274$ & $0.1681$ & $0.2866$ \\
$d_{P,\infty}$ & $0$ & $0.0626$ & $0.0571$ & $0.6157$ & $0.4005$ \\
\hline
$H_0\ [{\rm km\,s^{-1}\,Mpc^{-1}}]$ & $66.96$ & $66.09$ & $66.09$ & $72.10$ & $64.48$ \\
$\Omega_{\rm b}h^2$ & $0.022$ & $0.022$ & $0.022$ & $0.020$ & $0.020$ \\
$\Omega_{\rm c}h^2$ & $0.181$ & $0.199$ & $0.198$ & $0.104$ & $0.095$ \\
$n_s$ & $0.965$ & $0.925$ & $0.929$ & $1.100$ & $1.100$ \\
$\ln(10^{10}A_s)$ & $3.046$ & $3.096$ & $3.098$ & $2.900$ & $2.911$ \\
$\tau$ & $0.055$ & $0.090$ & $0.090$ & $0.076$ & $0.070$ \\
\hline\hline
\end{tabular*}
\end{table*}

Table~\ref{tab:results} summarizes the best-fit cosmological parameters and power-spectrum distances for the unidirectional IDE models, while Fig.~\ref{fig1} shows the corresponding coupling histories together with that of FREE. We find that NEG provides a better match to FREE than POS under both criteria. The distances $(d_{P,2},d_{P,\infty})$ are $(0.0270,0.0626)$ for $\mathrm{NEG}_2$ and $(0.0274,0.0571)$ for $\mathrm{NEG}_\infty$, with the corresponding POS minima being about six and seven times larger, respectively. We observe that before the reversal in FREE, the couplings in both best-fit NEG models remain close to zero, resulting in weak energy transfer from DE to CDM. During the same period, FREE transfers energy from CDM to DE. Near the present, both NEG fits have more negative couplings than FREE, corresponding to stronger energy transfer from DE to CDM. Both fits yield a present-day physical CDM density parameter of $\Omega_{\rm c}h^2\simeq0.20$, compared with $0.181$ in FREE. For POS, the couplings are positive at early times and remain close to zero thereafter.

To examine the power-spectrum residuals of the two NEG fits, we define the power ratio and percentage residual for each fit $X=\mathrm{NEG}_q$ with $q\in\{2,\infty\}$ as
\begin{equation}
R_X(k,a)=\frac{P_{\mathrm{FREE}}(k,a)}{P_X(k,a)},
\end{equation}
\begin{equation}
\Delta_P(k,a)=100\bigl[R_X(k,a)-1\bigr].
\end{equation}

\begin{figure}[htbp]
\centering
\includegraphics[width=0.95\columnwidth]{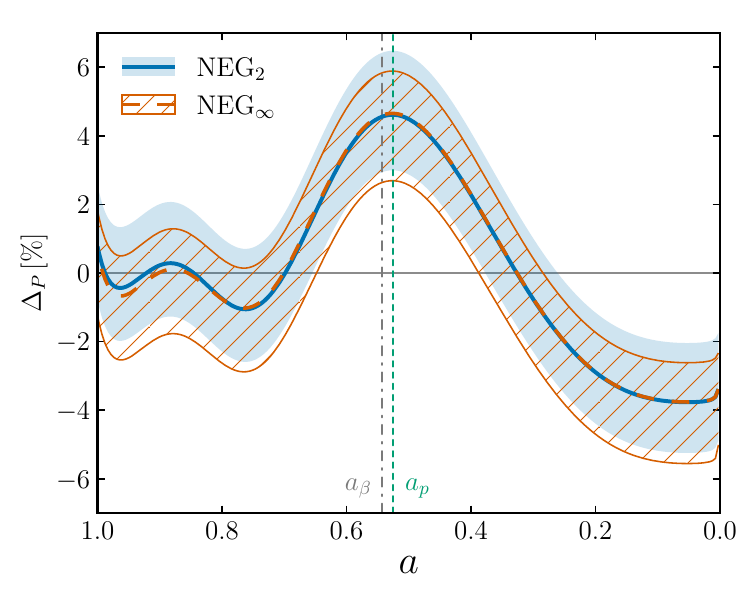}
\caption{Percentage power residuals $\Delta_P$ of FREE relative to the NEG fits. At each $a$, central curves show the wavenumber mean and filled bands span the min--max range. The scale factor $a_p$ marks the peak of the mean residual.}
\label{fig2}
\end{figure}

\begin{figure}[htbp]
\centering
\includegraphics[width=0.95\columnwidth]{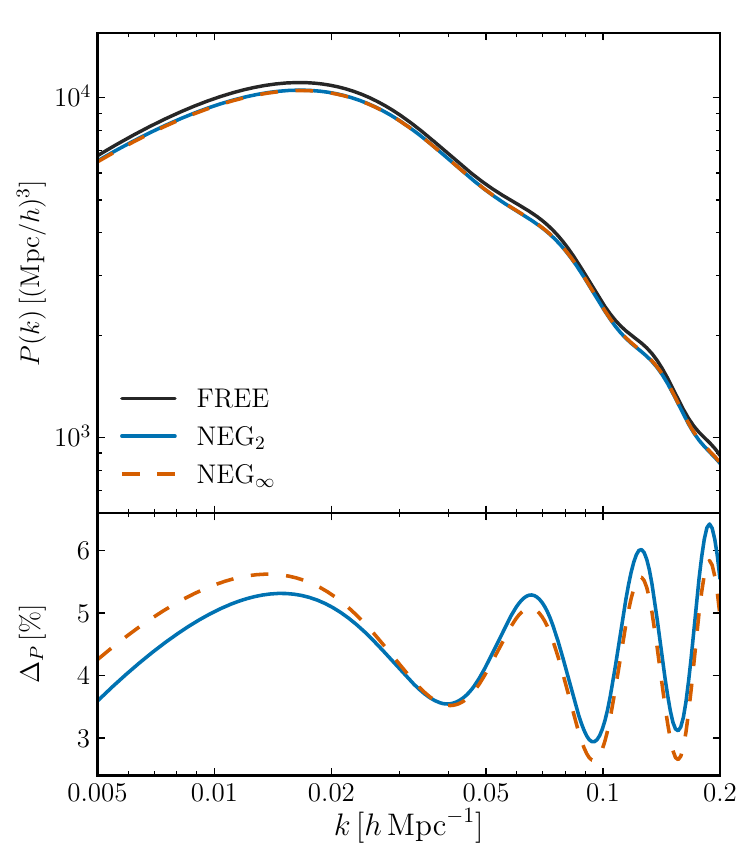}
\caption{Linear matter power spectra at $a=a_\beta$ (top) and the percentage excess of FREE over each NEG fit (bottom).}
\label{fig3}
\end{figure}

We show the wavenumber mean $\overline{\Delta}_P(a)$ as central curves and the min--max range of $\Delta_P(k,a)$ as filled bands in Fig.~\ref{fig2}. At $a\simeq0$, $P_{\mathrm{FREE}}$ is about $3.4\%$ below both NEG spectra on average, which may be partly attributed to the higher primordial amplitudes and lower spectral indices in the NEG fits. The mean residual crosses zero at $a\simeq0.326$, reaches $4.62\%$ at $a_p\simeq0.526$ for $\mathrm{NEG}_2$ and $4.66\%$ at $a_p\simeq0.527$ for $\mathrm{NEG}_\infty$, and falls to about $4.6\%$ in both fits at the reversal, $a_\beta\simeq0.543$.

At fixed $k$, the logarithmic growth rate of the matter perturbation amplitude $\sqrt{P_Y}$ is $f_{\rm m,Y}=\tfrac12\partial\ln P_Y/\partial\ln a$ in model $Y=\mathrm{FREE}$ or $X$. The power ratio then evolves as
\begin{equation}
\frac{\partial R_X}{\partial\ln a}
=2R_X\bigl(f_{\rm m,\mathrm{FREE}}-f_{\rm m,X}\bigr).
\label{eq:power_residual_growth}
\end{equation}
The mean power-spectrum residual reaches a peak at $a=a_p$ when the wavenumber average of $\partial R_X/\partial\ln a$ vanishes and changes sign from positive to negative. To explain why this happens before the reversal ($a_p < a_\beta$), we approximate $f_{\rm m,Y}$ by the growth rate $f_{\rm bc,Y}$ of the dominant baryon and CDM perturbations. On subhorizon scales, combining Eq.~\eqref{eq:cdm_continuity} with the baryon continuity equation gives
\begin{equation}
f_{\rm m}\sim f_{\rm bc}\equiv\frac{\dot\delta_{\rm bc}}{H\delta_{\rm bc}}
\simeq
\underbrace{\frac{S}{H\delta_{\rm bc}}}_{g}
+\underbrace{\frac{\beta\rho_{\rm de}}{\rho_{\rm bc}}}_{s_Q},
\label{eq:bc_growth_balance}
\end{equation}
where $\rho_{\rm bc}=\rho_{\rm b}+\rho_{\rm c}$ and $\delta_{\rm bc}=(\delta\rho_{\rm b}+\delta\rho_{\rm c})/\rho_{\rm bc}$, neglecting the baryon velocity divergence and the DE perturbation in the growth equation. The terms $g$ and $s_Q$ describe metric compression and the direct effect of energy transfer, respectively.

At the reversal ($a=a_\beta$), the couplings in both FREE and NEG are close to zero, so the energy-transfer term $s_Q$ is negligible and the difference in their perturbation growth rates is mainly determined by the metric compression term $g$. As shown in Table~\ref{tab:results}, both NEG fits have higher present-day CDM densities than FREE, indicating a larger $g$ in NEG near $a_\beta$ and thus a negative value of $\partial R_X/\partial\ln a$ at the reversal. Therefore, as the energy-transfer advantage of FREE gradually weakens, the metric compression advantage of NEG becomes dominant before $a_\beta$. Consequently, the wavenumber average of $\partial R_X/\partial\ln a$ changes from positive to negative before the reversal, causing the mean power-spectrum residual to peak at $a_p<a_\beta$.

Figure~\ref{fig3} shows the scale dependence of the matter power spectra and their residuals at $a=a_\beta$. FREE and the two NEG fits have similar overall power-spectrum shapes, with broad maxima near $k\simeq0.015~h\,{\rm Mpc}^{-1}$, where both residual curves also exhibit local maxima. At larger $k$, both residual curves show oscillations with similar peak and trough positions. The residuals remain positive across all sampled wavenumbers, ranging from $2.94\%$ to $6.42\%$ for $\mathrm{NEG}_2$ and from $2.64\%$ to $5.84\%$ for $\mathrm{NEG}_\infty$, with differences of less than $0.7\%$ between the two curves.

\section{Conclusion}\label{sec4}

In this work, we tested how a unidirectional dark-sector interaction can reproduce the linear total-matter power spectrum of a model with a reversal in dark-sector energy transfer. We calibrated FREE to the best-fit SIDE model and jointly varied the coupling history and cosmological parameters in the NEG and POS branches. NEG gave the closer match under both the rms and maximum absolute logarithmic mismatch criteria.

Unidirectional interactions closely reproduced the expansion history of FREE in separate background fits, yet a residual persisted in the best-fitting matter power spectra. At the reversal, $a_\beta\simeq0.543$, $P_{\mathrm{FREE}}$ exceeded each of the two best-fitting NEG spectra throughout the sampled wavenumber range, with a mean excess of about $4.6\%$. In both fits, the mean excess peaked near the reversal on its early-time side, at $a_p\simeq0.526$.

Overall, our results demonstrate that the reversal in dark-sector energy transfer indeed leaves an imprint on cosmic structure formation. Future high-precision measurements of cosmic structure growth from surveys such as LSST, Euclid, and Roman are expected to further assess the detectability of this imprint and provide important insights into the evolution of dark-sector interactions.

\section*{Acknowledgments}
We thank Yi-Min Zhang, Zhao-Yu Li and Hui Li for their helpful discussions. This work was supported by the National Natural Science Foundation of China (Grants Nos. 12533001 and 12473001), the National SKA Program of China (Grants Nos. 2022SKA0110200 and 2022SKA0110203), the China Manned Space Program (Grant No. CMS-CSST-2025-A02), and the Programme of Introducing Talents of Discipline to Universities (Grant No. B16009). OpenAI's ChatGPT and Codex (GPT-6 Astra) were used to improve the language of the manuscript, cross-check algebraic calculations and derivations, and assist with code modification and numerical checks. The authors take full responsibility for the scientific content and conclusions of this work.

\appendix

\section{Degeneracy in the background expansion history}\label{background}

\begin{figure}[!htbp]
\centering
\includegraphics[width=0.85\linewidth]{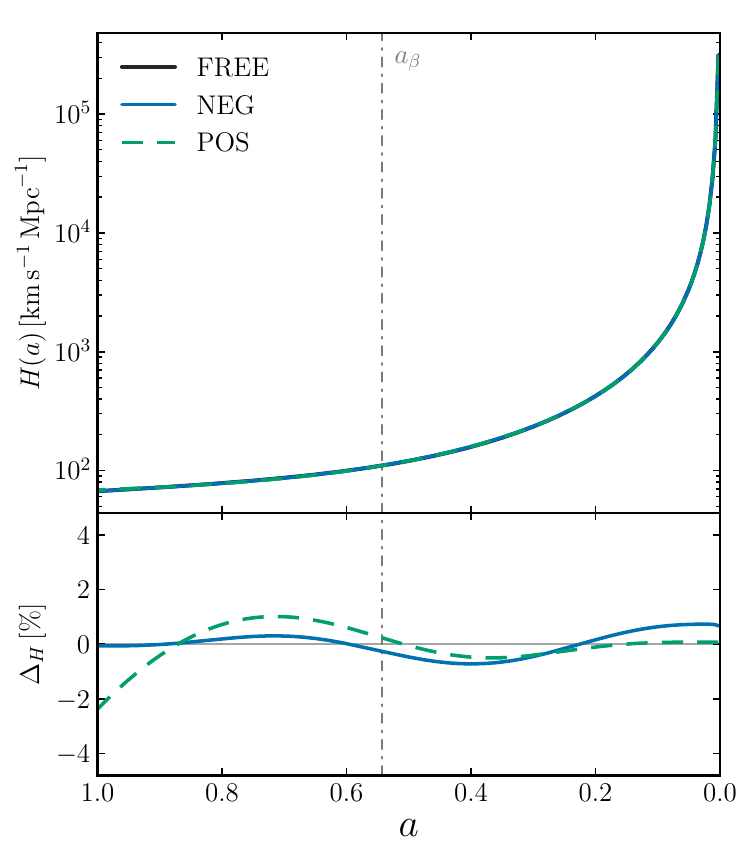}
\caption{Expansion histories of FREE and the best-fitting unidirectional models (top) and their percentage residuals $\Delta_H=100[H_{\mathrm{FREE}}/H_X-1]$ (bottom).}
\label{fig:background_appendix}
\end{figure}

For each unidirectional branch $X$, we fit $H_X(a)$ to $H_{\mathrm{FREE}}(a)$ by minimizing
\begin{equation}
d_H=\left[\frac{1}{N_a}\sum_{i=1}^{N_a}\ln^2\!\left(\frac{H_X(a_i)}{H_{\mathrm{FREE}}(a_i)}\right)\right]^{1/2},
\end{equation}
using the same 69 equal-width scale-factor bins as the power-spectrum fits. For each branch, we initialize \texttt{BOBYQA} by projecting the FREE coefficients onto the allowed sign interval. In addition to the 24 coupling coefficients, we vary $H_0$ and the combined baryon and CDM density $\omega_{\rm bc}\equiv(\Omega_{\rm b}+\Omega_{\rm c})h^2$ within the priors implied by Table~\ref{tab:parameter_bounds}. The background fits in Fig.~\ref{fig:background_appendix} give rms logarithmic mismatches $d_H=0.0042$ for NEG and $0.0066$ for POS, or about $0.42\%$ and $0.66\%$, respectively.

% \clearpage
\bibliography{main}

\end{document}